\documentclass[
 superscriptaddress,
preprint,
 amsmath,amssymb,
 aps,
 prx
]{revtex4-2}

\usepackage{xcolor}

\usepackage{footmisc}
\usepackage{graphicx}
\usepackage{dcolumn}
\usepackage{bm}
\usepackage{rotating}
\usepackage[normalem]{ulem}

\begin{document}

\preprint{APS/123-QED}

\title{Field-induced intermediate phases via quantum–entropic competition in the triangular supersolid magnet K$_2$Co(SeO$_3$)$_2$}

\author{Kwangwoo Shin}
\thanks{These authors contributed equally to this work.} 
 \affiliation{Department of Physics, Korea University, Seoul, 02841, Korea}
\author{Changhyun Koo}%
\thanks{These authors contributed equally to this work.}
\affiliation{Department of Physics, Sungkyunkwan University, Suwon 16419, Republic of Korea}%
\author{Jaehyeon Shin}%
\affiliation{Department of Physics, Yonsei University, Seoul 03722, Republic of Korea}%
\author{Owan Cho}%
\affiliation{Department of Physics, Korea Advanced Institute of Science and Technology, Daejeon 34141, Republic of Korea}%
\author{Hyeongseok Lee}%
 \affiliation{Department of Physics, Korea University, Seoul, 02841, Korea}
\author{Jaewook Kim}%
\author{Sungdae Ji}%
\affiliation{Advanced Quantum Materials Research Center, Korea Atomic Energy Research Institute, Daejeon 34057, Republic of Korea}%
\author{Vikash Sharma}%
\author{Yoshimitsu Kohama}%
\affiliation{Institute for Solid State Physics, University of Tokyo, Kashiwa, Chiba 277-8581, Japan}%
\author{Motoi Kimata}%
\affiliation{Advanced Science Research Center, Japan Atomic Energy Agency, Tokai, Ibaraki 319-1195, Japan}%
\author{Mitsuru Akaki}%
\author{Hiroyuki Nojiri}%
\affiliation{Institute for Materials Research, Tohoku University, Sendai 980-8577, Japan}%
\author{Hyun-Yong Lee}%
\affiliation{Division of Semiconductor Physics, Korea University, Sejong 30019, Republic of Korea}%
\author{Jae Hoon Kim}%
\email{super@yonsei.ac.kr}
\affiliation{Department of Physics, Yonsei University, Seoul 03722, Republic of Korea}%
\author{SungBin Lee}%
\email{sungbin@kaist.ac.kr}
\affiliation{Department of Physics, Korea Advanced Institute of Science and Technology, Daejeon 34141, Republic of Korea}%
\author{Kwang-Yong Choi}%
 \email{choisky99@skku.edu}
\affiliation{Department of Physics, Sungkyunkwan University, Suwon 16419, Republic of Korea}%
\author{Jae-Ho Chung}%
 \email{jaehc@korea.ac.kr}
 \affiliation{Department of Physics, Korea University, Seoul, 02841, Korea}

\date{\today}

\begin{abstract}
Spin supersolids combine spin-density-wave and superfluid orders, simultaneously breaking translational and continuous spin-rotational symmetries. Yet, despite this rich pattern of symmetry breaking, it remains unanswered whether any remnant order survives once the primary supersolid phase melts. Combining high-field measurements and quantum many-body theory, we explore emergent phases associated with two spin-supersolid (SS) states separated by a robust 1/3-magnetization plateau in the spin-½ XXZ triangular-lattice antiferromagnet K$_2$Co(SeO$_3$)$_2$. Remarkably, both SS states evolve into the adjacent up-up-down (UUD) plateau phase through intermediate crossover regimes. Near the low-field boundary of the plateau, we uncover a polarity crossover that extends deep into the $Z_3$ symmetry-broken UUD phase and connects to the zero-field $Z_6$ Berezinskii–Kosterlitz–Thouless transition above the Y-type supersolid. On the high-field side, specific heat measurements reveal an additional phase transition above the high-field supersolid state, for which our theoretical analysis suggests a potential bond-nematic phase with broken lattice rotational symmetry. These findings reveal hierarchical sequences of symmetry breaking transitions  in a triangular supersolid magnet, illustrating how quantum fluctuations, thermal entropy, and symmetry constraints conspire to shape multi-stage phase transitions.

\begin{description}
\item[Keywords]
spin supersolid, quantum magnet, phase transition
\end{description}
\end{abstract}

\maketitle


\section{Introduction}

In strongly correlated systems, competing tendencies toward order and entropic fluctuations frequently engender exotic phases that do not fit into conventional symmetry-breaking descriptions. Composite order is a striking example: it can emerge as a residual form of organization and persist even after a more complex primary phase has melted
\cite{Kivelson1998,Zaanen2004,Fradkin2010,Mydosh2011,Shannon2006,Fernandes2012,Fernandes2019}. 
Arising from a delicate balance between quantum coherence and thermal entropy, such phases retain long-range order in composite combinations of the primary order parameters, exhibiting symmetry-breaking patterns distinct from those of the parent phase
\cite{Xu2008,Laimei2014,Fernandes2014}. Consequently, these elusive states offer a unique window into the hierarchy of symmetry breaking in quantum many-body systems.

\begin{figure}
\includegraphics[width=0.8\linewidth]
{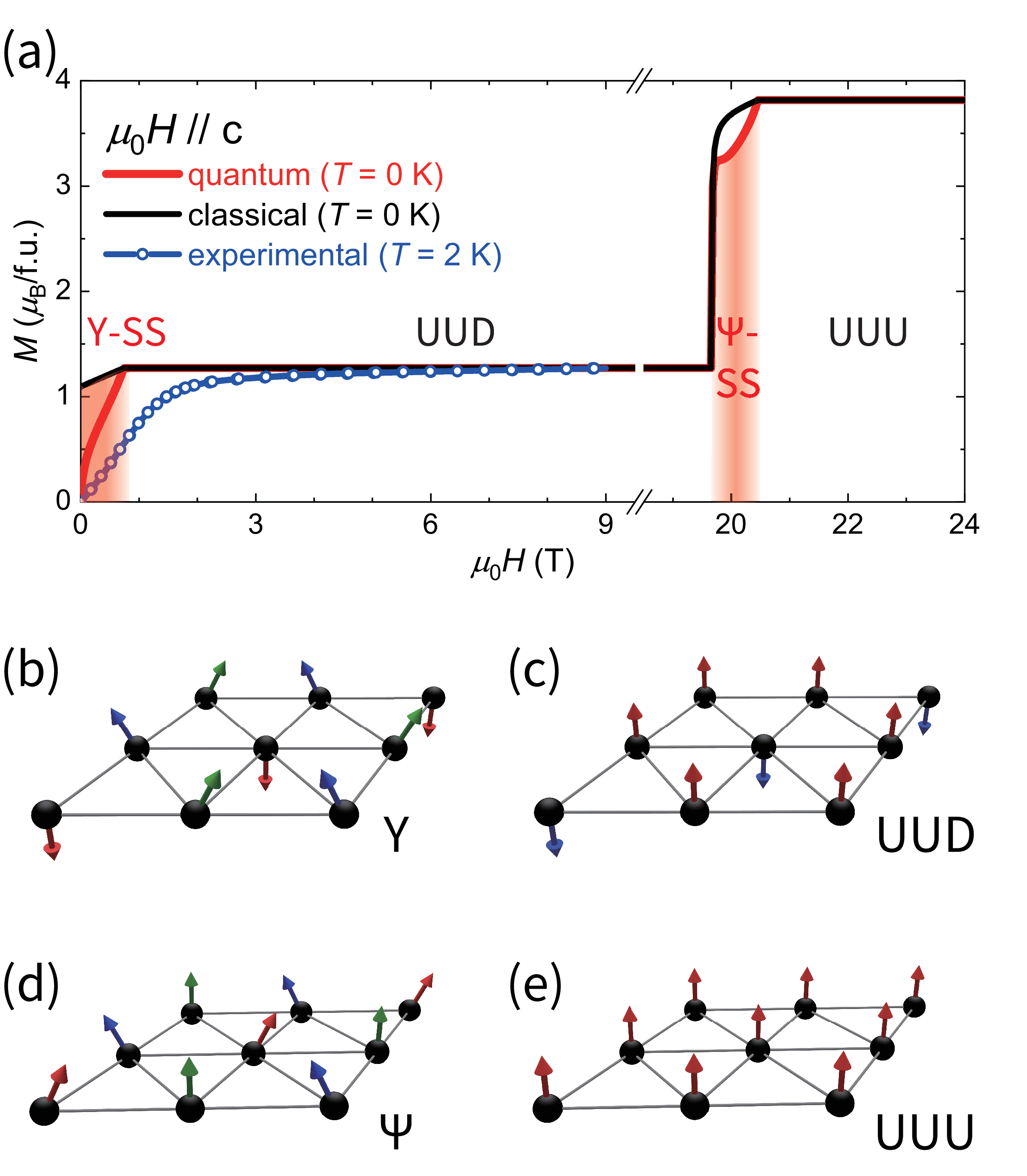}\caption{\label{fig:1} Magnetic-field dependence of putative ground states of the XXZ $S=1/2$ triangular lattice antiferromagnet. (a) Magnetization M per Co$^{2+}$ as a function of external magnetic field $\mu_0H$ (0-24 T). Theoretical curves are obtained by linear spin-wave theory using exchange parameters from THz spectroscopy (Fig. \ref{fig:4}) the red line includes quantum corrections, whereas the black line represents the classical limit. Blue open circles denote experimental data at $T=$ 2 K. Distinct regions of the magnetization curve correspond to different ground states at $T=$ 0 K, identified by iDMRG calculations on a $(W,L)=(9,3)$ cylinder. (b-e) Schematics of the spin configurations on the triangular lattice illustrate the sequence of ground states stabilized under increasing field: Y-SS (b), UUD (c), $\Psi$-SS (d) and UUU (e) phases, respectively.}
\end{figure}

The spin-½ XXZ antiferromagnet on a triangular lattice ($\alpha = J_{xy}/J_z$) provides a canonical platform for witnessing such fluctuation-driven phenomena, particularly in the case of Ising anisotropy ($\alpha <$ 1) \cite{Starykh2015,Wessel2005,Heidarian2005,Boninsegni2005}. Figure \ref{fig:1}(a) maps the ground-state evolution along with the corresponding magnetization curves under an out-of-plane magnetic field ($H \parallel c$). At zero field, a Y-type spin supersolid (SS) state is established, combining the superfluid coherence of entangled transverse spin pairs with a $\sqrt3\times\sqrt3$  spin-density modulation \cite{Heidarian2010}. In this phase, spins in one of the three sublattices point downward, while those in the other two cant upwards [Fig. \ref{fig:1}(b)]. Crucially, the melting of this Y-SS phase proceeds via multi-step Berezinskii–Kosterlitz–Thouless (BKT) transitions, bringing about an intermediate regime that is described by the Ising order without phase coherence of the transverse component \cite{Sheng1992,Capriotti1999,Melchy2009,Damle2015}. As the magnetic field increases, the system enters a collinear up–up–down (UUD) spin-solid phase exhibiting a 1/3-magnetization plateau [Fig. \ref{fig:1}(c)] \cite{Chubukov1991,Liao2021,Ulaga2024} and, subsequently, a re-entrant SS state before the full saturation. In this high-field regime, quantum many-body theory suggests two competing coplanar SS candidates: the V-SS \cite{Sellmann2015,Yamamoto2014} and the $\Psi$-SS \cite{Xu2025}. Notably, the $\Psi$ state breaks the C$_3$ rotational symmetry by selecting a specific direction for the polarized sublattice along the field [Fig. \ref{fig:1}(d)].

Tantalizing experimental signatures for such SS phases have recently been observed in the spin-½ XXZ triangular-lattice antiferromagnets Na$_2$BaCo(PO$_4$)$_2$ ($\alpha$ = 0.58) \cite{Gao2022,Xiang2024} and K$_2$Co(SeO$_3$)$_2$ ($\alpha$ = 0.07) \cite{Zhu2024,Zhu2025}. In particular, in K$_2$Co(SeO$_3$)$_2$, neutron-scattering and specific-heat measurements reveal signatures of low-field supersolidity below 0.7 T, including both Goldstone and pseudo-Goldstone excitations alongside two successive specific-heat anomalies associated with $Z_6$ and $U(1)$ BKT transitions \cite{Zhu2025}. Conversely, the high-field V/$\Psi$-type SS regimes remain poorly characterized because the saturation field of ~20 T limits available measurements \cite{Chen2026}. Their proximity to the UUD plateau highlights the importance of interplay between quantum fluctuations and thermal entropy in shaping intermediate orders and the overall temperature–field phase landscape.

In this work, we map the temperature–magnetic field phase diagram of K$_2$Co(SeO$_3$)$_2$ up to 25 T using specific-heat, magnetization, magnetocaloric-effect (MCE), and terahertz (THz) time-domain spectroscopy measurements. Critically, we uncover two additional regimes beyond the established Y- and the elusive $\Psi$-type SS and the UUD phase: (i) a polarity crossover continuously connected to the zero-field $Z_6$ BKT transition up to 3 T deep inside the UUD phase boundary, and (ii) a precursor of the high-field SS phase near 20 T at the high-field end of the plateau phase. Finite-temperature tensor-network simulations establish this high-field regime as a bond-nematic phase, formed by the melting of the diagonal and off-diagonal orders of the high-field SS. Complementarily, infinite density-matrix renormalization group (iDMRG) calculations determine the ground state of this high-field SS to be of the $\Psi$-type. These findings demonstrate that thermal entropy and underlying symmetry are decisive for shaping the phase structure in the supersolid magnet K$_2$Co(SeO$_3$)$_2$. 

\section{Results}

\subsection{Heat capacity}

\begin{figure}
\includegraphics[width=0.9\linewidth]
{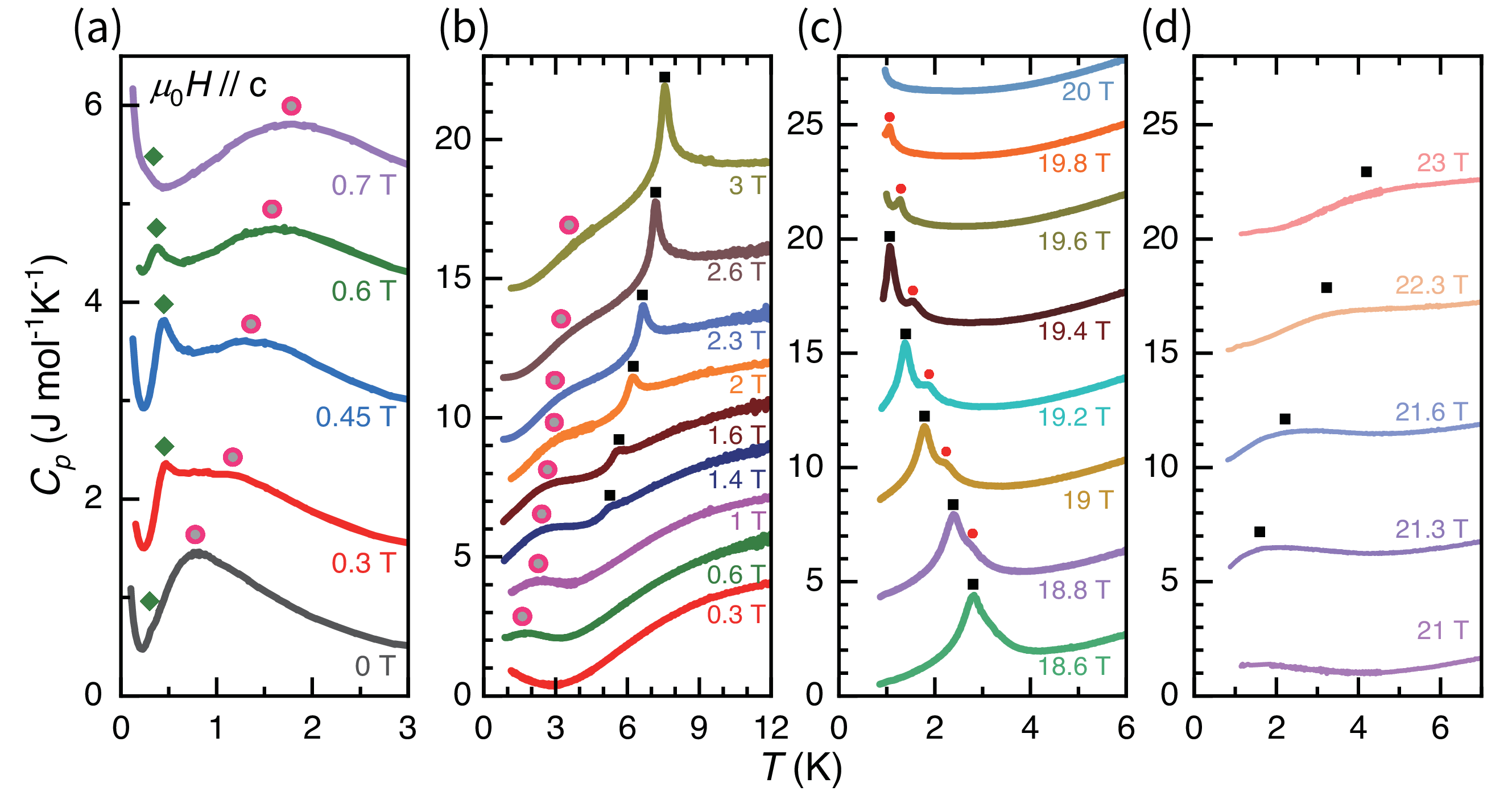}\caption{\label{fig:2} Temperature dependence of the specific heat $C_p$ at selected magnetic fields with $\mu_0H\parallel$ c, revealing anomalies associated with magnetic phase transitions and crossovers. Data span low-field regime ($<$ 1 T) down to $T\approx$ 0.1 K (a), intermediate-field regime (0.3-3 T; b), high-field regime (18.6-20 T; c), and polarized regime (21-23 T; d). Colored symbols highlight anomalies used to construct the phase diagram: green diamonds (Y-SS), pink circles ($Z_6$ BKT crossover), black squares (PM-UUD/UUU boundaries), and red circles (bond nematic phase).}
\end{figure}

We begin by examining the temperature dependence of the specific heat of K$_2$Co(SeO$_3$)$_2$, $C_p\left(T\right)$, measured in magnetic fields ($\mu_0H\le$ 24 T) applied perpendicular to the triangular layers. In Fig. \ref{fig:2}, we exhibit representative datasets at selected fields, with the full field-dependent data provided in Fig. S2 of the Supplemental Information (SI) \cite{supplemental}. For magnetic fields below 1 T, $C_p(T)$ was measured down to $T\approx$ 0.1 K [Fig. \ref{fig:2}(a)], revealing a double-peak feature: a higher-T broad hump centered at $T$ = 0.8 K (pink circles) and a lower-$T$ sharp peak at $T$ = 0.3 K (green diamonds) and $\mu_0H$= 0.3 T. These two successive anomalies correspond to the $Z_6$ and $U(1)$ BKT transitions, respectively, thereby confirming the Y-type SS and in agreement with the previous reports in Refs. \cite{Zhu2024,Zhu2025}. As the magnetic field increases, the lower-$T$ peak initially shifts slightly upward before bending downward and vanishing near 0.7 T, delineating the upper boundary of the Y-type SS phase. In contrast, the higher-$T$ peak increases steadily to higher temperatures with increasing field. 

\begin{figure}
\includegraphics[width=0.95\linewidth]
{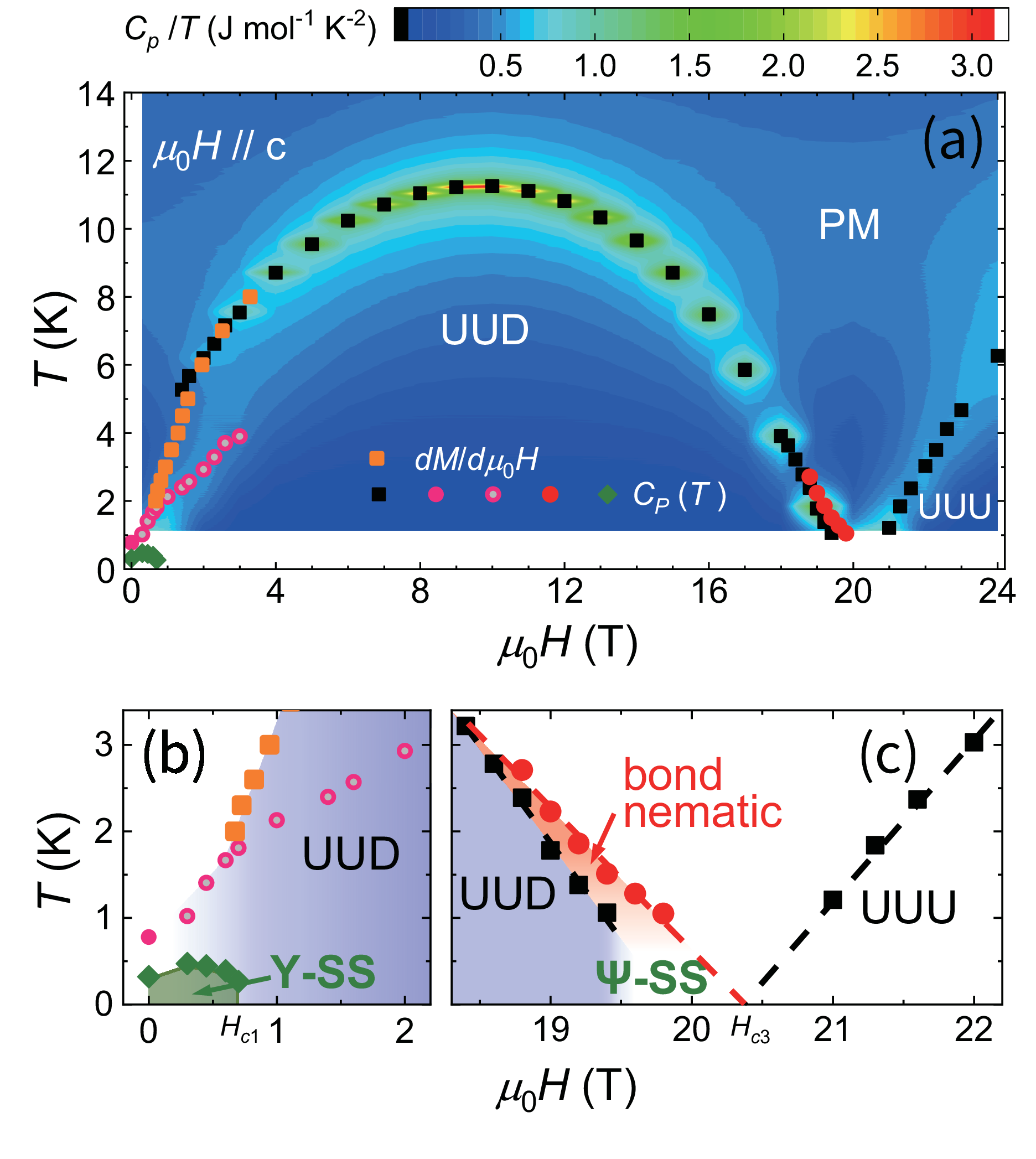}\caption{\label{fig:3} Temperature-field phase diagram derived from specific heat and dc magnetization data. The diagram in (a) shows the full landscape, while those in (b) and (c) zoom into the low- and high-field boundaries of the PM-UUD region, respectively. Orange squares in (a) and (b) denote transition points extracted magnetization measurements (see Fig. S3 in the SI). Dashed lines in (c) are guides to the eye. $H_{c1}$ and $H_{c3}$ mark the critical fields for Y-UUD and bond nematic-UUU transitions, respectively.}
\end{figure}

For fields above 1 T, on the other hand, the specific heat was measured down to $T\cong$ 1 K. As shown in Fig. \ref{fig:2}(b), the $\lambda$-shaped peak pops up for $\mu_0H >$1.4 T, while the hump associated with the $Z_6$ BKT transition shifts to higher temperatures and eventually disappears above 3 T. The $\lambda$-anomaly is attributed to the three-state Potts transition from the paramagnetic (PM) phase to the long-range-ordered UUD state. The resulting color map of $C_p(T)/T$ in the $T-\mu_0H$ plane [Fig. \ref{fig:3}(a)] shows a dome-shaped phase boundary, reaching the maximum transition temperature of $T=$ 11.2 K. Notably, the evolutions of $C_p(T)/T$ on the low- and high-field sides of this dome are nearly symmetrical about the central field of $\mu_0H\approx$ 9.6 T down to temperatures of $T=$ 3 K. Departures from this symmetry become apparent in the boundaries of the Y-SS and the V/$\Psi$-SS phases, alluding to the distinct symmetry and spin dynamics of the respective SS states. We note that, whereas the broad hump above the Y-SS phase reflects pre-transitional fluctuations of an order that has yet to set in, the hump in this crossover regime lies below the main $\lambda$-peak. In this regime, the $C_3$-breaking sublattice order is already established, while individual majority spins continue to flip thermally into the time-reversed down-down-up (DDU) configuration. The hump marks the gradual freezing of these minority-polarity fluctuations, at a scale set by the Zeeman splitting —hence its monotonic increase to higher temperatures with field.

Contrary to the low-field side, the high-field $C_p(T)$ data exhibit no broad hump below the $\lambda$-peak. Instead, a small secondary anomaly appears on the high-$T$ side of the primary transition in the field range below $\mu_0H=$ 20 T [Fig. \ref{fig:2}(c)]. While appearing as a subtle shoulder to the PM-UUD transition at 18.8 T, this feature becomes increasingly stronger and well separated at higher fields, persisting down to the lowest accessible temperature $T=$ 1 K at $\mu_0H=$ 19.8 T [Fig. \ref{fig:1}(c)]. We note that a similar double-peak structure has recently been observed in dc magnetization in the temperature range $\lesssim$ 9 K \cite{Chen2026}, although the maximum temperature of the secondary anomaly in our heat capacity data is significantly lower. Finally, at fields exceeding 20 T, the specific heat response transitions to a broad Schottky-like peak, characteristic of gapped excitations in the fully polarized up-up-up (UUU) phase [see Fig. \ref{fig:2}(d)].

\subsection{$T$-$B$ phase diagram}

We constructed the temperature-field phase diagram of K$_2$Co(SeO$_3$)$_2$ from field-dependent $C_p(T)$ and magnetization measurements. The extracted critical temperatures are overlaid on top of the $C_p/T$ contour map in Fig. \ref{fig:3}(a). Across a wide field range of $\mu_0H=$ 3 – 18.5 T, we observe a single, dome-shaped Potts transition from the PM to the 1/3-plateau state. In sharp contrast, both the low-field regime ($\mu_0H <$ 3 T) and the high-field regime (18 T $<\mu_0H<$ 20 T) display an intricate phase landscape, which is the central focus of our study.

First, we delve into the transition from the PM to the UUD phase at low fields. Since the specific heat data [Fig. \ref{fig:2}(b)] allow us to trace the Potts transition line (black squares) only down to 1.4 T, we complement them with dc magnetization data to extend the PM-UUD phase boundary to the critical field $\mu_0H_{c1}=$ 0.7 T. As detailed in Fig. S3, the field derivative of the magnetization, $\mu_0^{-1}dM/dH$, exhibits broad peak-like structures centered around $\mu_0H\cong$ 0.7 T at $T =$ 2 K, which gradually shifts to higher fields with increasing temperature. The resulting critical temperatures [orange squares in Fig. \ref{fig:3}(a)] coincide with those obtained from the specific-heat anomalies (black squares) throughout the field range $\mu_0H =$ 1.4-4 T. These points smoothly extend the PM–UUD phase boundary and, upon lowering the field, converge at $T\approx$ 2 K and $\mu_0H\approx$ 0.7 T (pink open circles) with the low-field crossover line that originates from the zero-field $Z_6$ BKT transition (pink filled circles). At this convergence point, the discrete lattice symmetry and BKT physics intersect.

Next, we turn to the low-field regime of the UUD phase ($\mu_0H =$ 0.7 - 3 T), where the BKT-like correlations persist beneath the Potts transition, giving rise to a distinct low-temperature crossover. In this range, for instance, the magnetization at $T=$ 2 K does not immediately reach its plateau at $\mu_0H_{c1}\approx$ 0.7 T [Fig. \ref{fig:1}(a)], implying the presence of unquenched transverse fluctuations. Notably, this low-temperature regime connects smoothly to the intermediate polarity crossover produced by the melting of the Y-SS phase, where strong transverse quantum fluctuations remain active. When a magnetic field rigidifies the UUD Ising sector, the effective $Z_6$ anisotropy experienced by the remaining transverse modes is reduced, enabling BKT-like correlations to persist to higher temperatures and pushing the crossover upward.

Lastly, the high-field phase boundaries [Fig. \ref{fig:3}(c)] expose an intermediate regime in the vicinity of both the UUD and high-field SS transitions. Extrapolating the transition lines to $T=$ 0 K suggests that the UUD and UUU boundaries fall approximately onto $\mu_0H_{c2}\cong$ 19.8 T and $\mu_0H_{c3}=$ 20.3 T, respectively. Within our accessible temperature window above 1 K, however, we do not find any hints of the predicted high-field SS phase. Considering that the low- and high-field SS phases in Na$_2$BaCo(PO$_4$)$_2$ occur on comparable temperature scales \cite{Gao2022,Xiang2024}, we conjecture that the high-field SS in K$_2$Co(SeO$_3$)$_2$ is stabilized at very low temperatures below $T\approx$ 0.3 K within the narrow field window of 19–20 T. As demonstrated by our tensor-network calculations presented below, the magnetic parameters of K$_2$Co(SeO$_3$)$_2$ favor a $\Psi$-type SS in this high-field regime. More intriguingly, the intermediate regime in this field range corresponds to a stabilization of a bond-nematic phase.

\begin{figure}
\includegraphics[width=0.5\linewidth]
{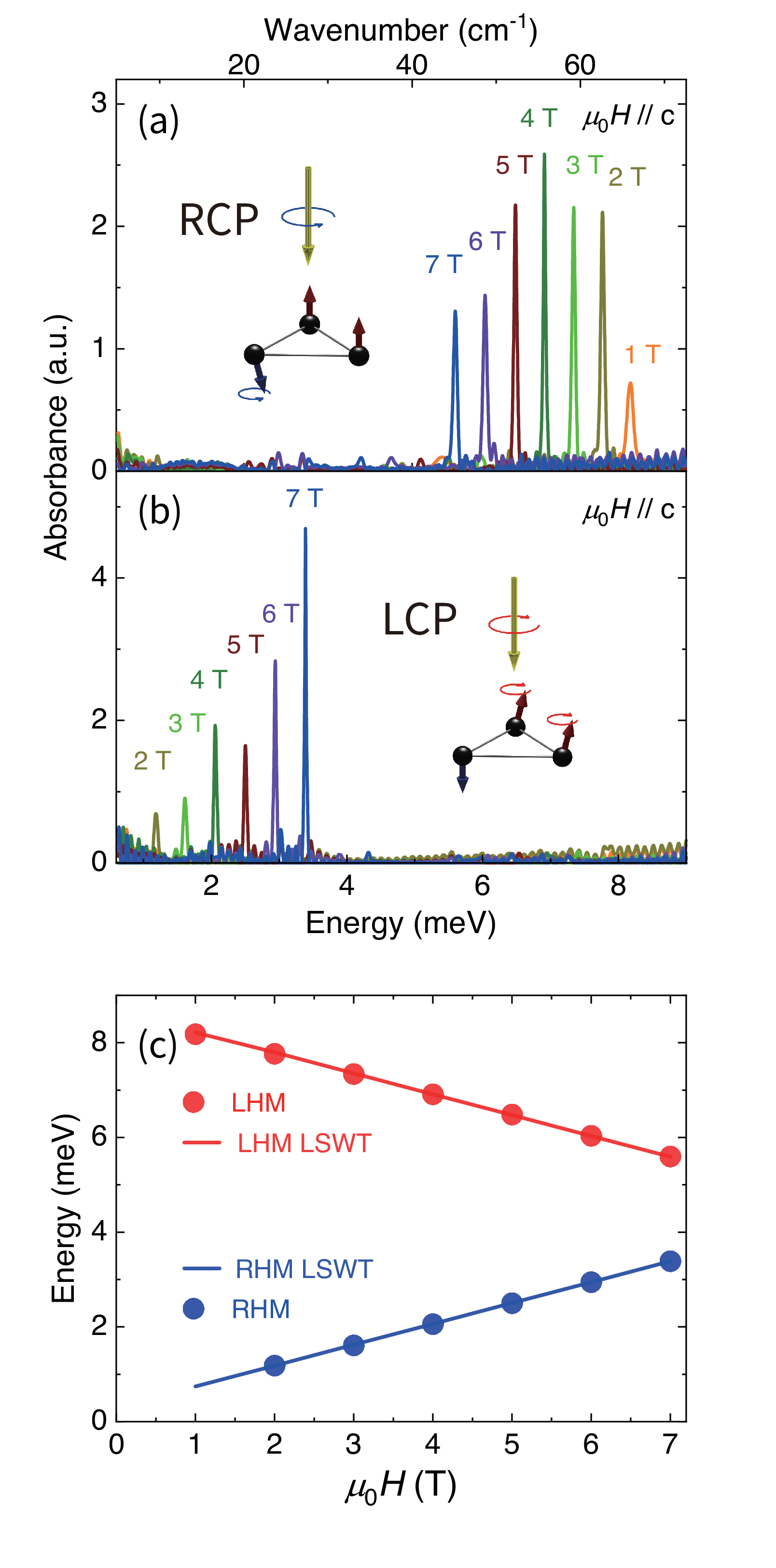}\caption{\label{fig:4} Circularly polarized THz spectroscopy of field-dependent magnon excitations in the UUD phase. (a,b) THz absorption spectra measured with left- (a) and right-circularly polarized (b) light at selected magnetic fields ($\mu_0H\parallel$ c), showing distinct field-dependent magnon peaks. Insets depict schematic spin precession modes associated with each polarization in the UUD phase. (c) Magnetic field dependences of the absorption peak energies for left-handed (LHM, red) and right-handed (RHM, blue) magnon modes. Solid lines represent theoretical fits based on linear spin wave theory, capturing the opposite dispersion trends of the two modes.}
\end{figure}

\subsection{Field dependence of magnons and spin Hamiltonian}

The magnetic Hamiltonian of K$_2$Co(SeO$_3$)$_2$ can be expressed in the following form, 

\begin{eqnarray}
H=\frac{1}{2}\sum_{<i,j>}[J_{xy}(S_i^xS_j^x+S_i^yS_j^y)+J_zS_i^zS_j^z] 
+g_z\mu_B B\sum_jS_j^z,
\end{eqnarray}

\noindent where $J_{xy}$ and $J_z$ are the in-plane and out-of-plane (Ising-type) exchange constants, respectively, and $<i,j>$ denotes the summation over nearest neighbor spin pairs. Although $l$-dependent modulations observed by neutron diffraction indicate finite interplane exchanges \cite{Zhu2024,Chen2026}, Ising-like anisotropy suggests that their transverse components should be vanishingly small. We thus use the minimal model consistent with the experimentally observed two dimensional spin dynamics. To determine quantitatively the magnetic parameters, we used THz spectroscopy to measure the $\mathrm{\Gamma}$-point magnon energies as a function of magnetic field strength. Whereas measurements were carried out with both linearly and circularly polarized light, the results are largely consistent. Accordingly, Fig. \ref{fig:4}(a) presents only the magnetic field dependences of magnon peaks observed with circular polarizations at $T=$ 1.6 K. Whereas no coherent signals were detected in zero field, magnon peaks appeared when the UUD phase is stabilized under the external magnetic field of $\mu_0H\geq$ 0.8 T. At $\mu_0H=$ 2 T, for instance, two modes were observed at $\hbar\omega=$ 1.18 meV and 7.80 meV, respectively. As shown in Fig. \ref{fig:4}(a), these excitations were selectively visible using circularly polarized lights, which are ascribed to transverse precessions of the up and down spins, respectively, resulting in mutually opposite magnon chirality [see the insets of Figs. \ref{fig:4}(a) and \ref{fig:4}(b)]. Upon ramping up the field strength, the two modes exhibited mutually opposite field dependences: the lower-energy mode blue-shifts, while the higher-energy one red-shifts [Fig. \ref{fig:4}(b)]. All these magnon properties are consistently reproduced by the linear spin-wave calculations. By fitting the field evolution of the observed magnon energies plotted in Fig. \ref{fig:4}(b), we obtain $J_{xy}=$ 0.217 meV, $J_z=$ 2.90 meV and $g_z=$ 7.63 with $\alpha\approx$0.075 in close quantitative agreement with earlier reports \cite{Zhu2025,Chen2026}. We also tested and ruled out the possible presence of sizable interlayer exchange couplings, as discussed in the SI \cite{supplemental}. These values provide the foundation for the tensor-network calculations used to model the bond nematic and SS phases presented in Section \ref{sec:theory}.

\subsection{Adiabatic magnetocaloric effect}

\begin{figure*}
\includegraphics[width=0.8\linewidth]
{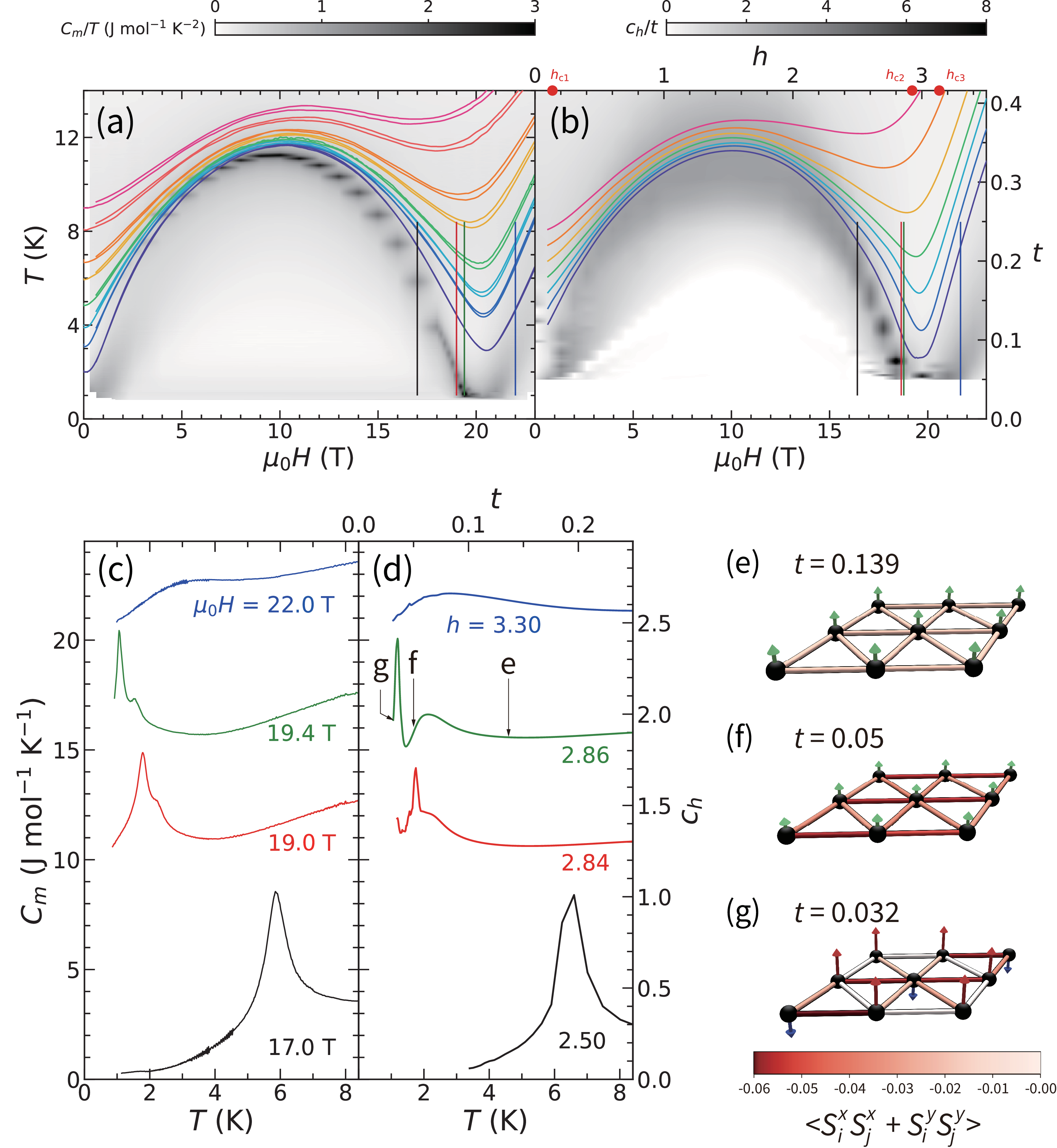}\caption{\label{fig:5} Magnetocaloric effect and magnetic specific heat: experimental data versus tensor-network calculations. (a,b) Experimental MCE curves (a) and calculated isentropic lines (b) overplotted on temperature-field $C_m/T$ or $c_h/t$ contours, respectively. In (b), the secondary axes with dimensionless units $t$ and $h$ are also shown. Critical fields $h_{c1}$, $h_{c2}$, and $h_{c3}$ in (b) are calculated by iDMRG on a $(W,L)=(9,3)$ cylinder, as discussed in the main text and the SI \cite{supplemental}. (c,d) Experimental $C_m(T)$ (c) and calculated $c_h(t)$ (d) curves at selected magnetic fields, revealing consistent sequences of thermodynamic anomalies. These selected fields are marked with vertical lines of corresponding colors in (a-b), respectively. In (a) and (c), experimental $C_m$ are the specific heat subtracted with phonon contribution. In (d), the secondary axes with dimensionless units $c_h$ and $t$ are also shown. (e-g) Real-space spin configurations calculated by iPEPO for $h=$ 2.86 at representative temperatures $t=$ 0.139, 0.05, and 0.032.} 
\end{figure*}

To gain insights into the thermodynamic property of K$_2$Co(SeO$_3$)$_2$ and to test the validity of our spin Hamiltonian model, we measured magnetocaloric effect (MCE) under magnetic fields up to $\mu_0H=$ 28 T. Figure \ref{fig:5}(a) shows the MCE curves, obtained under quasi-adiabatic conditions while the magnetic field was swept from 0 T to 28 T followed by sweeping back to 0 T. These data are overlaid on the monochrome $C_m/T$ contour map, where phonon contribution was subtracted from the contour previously shown in color in Fig. \ref{fig:3}(a) to obtain magnetic specific heat $C_m$. As the measurement began at $T=$ 1.5 K by ramping up the magnetic field from zero, the MCE curve shifted towards higher temperatures. The sample temperature rises upon increasing the field, reaching ~11 K near 10 T, then gradually decreases to $\sim 3$ K slightly above 20 T, before increasing again at higher fields. The down-sweep curve shows negligible hysteresis within experimental error. 

The overall shape of these experimental MCE curves apparently follows the PM-UUD and PM-UUU phase boundaries. This behavior strongly suggests that attempted transitions from the PM to the long-range ordered phases release significant entropy, thereby heating the sample. Although being counterintuitive for nominally second-order transitions, it reflects the strong Ising anisotropy of the investigated system. Similar MCE behaviors have recently been observed in the sister compound Rb$_2$Co(SeO$_3$)$_2$ \cite{Cui2025}. As the initial zero-field temperature is further raised, the subsequently measured MCE curves tended to stay above those measured from lower starting temperatures, with no apparent crossings.

\subsection{Numerical calculations (iDMRG and iPEPO)}\label{sec:theory}

To figure out the ground states at $T=$ 0 K as a function of the magnetic field, we
employed the iDMRG algorithm \cite{White1992,McCulloch2008} on a cylinder of circumference $W=9$, i.e., with nine sites around the periodic direction. The phase boundaries were determined by tracking abrupt changes in the magnetization as a function of magnetic field strength, which serve as a clear indicator of phase transitions. The corresponding numerical data are provided in the SI along with a detailed description of the calculation method \cite{supplemental}. Our simulations reveal the sequential emergence of Y-SS, UUD, $\Psi$-SS and UUU phases with increasing magnetic field. Most notably, the $\Psi$-SS phase is found to be stable in place of the conventionally expected V-SS phase \cite{Sellmann2015,Yamamoto2014}. The two states differ
only in the relative phase of the magnon condensates at the two inequivalent
Brillouin-zone corners, and they remain degenerate through quartic order in the Landau
expansion; their energy splitting is generated only at sixth order and is therefore
parametrically small (see the SI for the explicit expansion).
Semiclassical and cluster mean-field treatments resolve this small splitting in favor of V \cite{Sellmann2015,Yamamoto2014}, as does an iPEPS calculation restricted to a product state, i.e., to bond dimension $D=1$, where $D$ sets the amount of entanglement retained in the variational wave function \cite{Xu2025}. Once entanglement is admitted ($D\ge2$), the selection reverses in favor of $\Psi$ deep in the easy-axis regime \cite{Xu2025}; because these iPEPS calculations are formulated directly in the thermodynamic limit, they are free of finite-size effects by construction. Our iDMRG results are consistent with this picture: the $\Psi$ state is obtained on the $W=9$ cylinder used throughout this work, whereas the V-like state appears only on a narrower cylinder ($W=6$) and is therefore a finite-size artifact (see the SI). The conditions stabilizing the two orders are thus cleanly separated: V is favored in the semiclassical limit and toward weaker
anisotropy, whereas $\Psi$ is favored by the quantum fluctuations inherent to spin-$1/2$ systems deep in the easy-axis regime---precisely the regime of K$_2$Co(SeO$_3$)$_2$. 

To simulate thermal states at finite temperatures, we employed the infinite projected entangled pair operator (iPEPO) \cite{Nishino1996,Motoyama2022,Motoyama2025} and calculated thermal states as functions of reduced temperature $t \equiv k_BT/J_z$ and magnetic field $h \equiv g_z\mu_B\mu_0H/J_z$. We adopt this approach because unbiased finite-temperature methods face fundamental limitations: quantum Monte Carlo suffers from a severe sign problem in frustrated triangular antiferromagnets, while cylinder-based finite-temperature methods cannot capture the spontaneous breaking of the discrete symmetries, which thermal fluctuations restore on quasi-one-dimensional geometries. In contrast, the iPEPO operates directly in the two-dimensional thermodynamic limit, where finite-temperature symmetry breaking is well defined and can be detected unambiguously (see the SI for the details of the method and convergence checks). All calculations were performed with the anisotropy ratio set to
$\alpha\left(=\frac{J_{xy}}{J_z}\right)=$ 0.1 —a rounded value that lies within the
range 0.07–0.08 reported for this compound and does not alter the physics of the strong
easy-axis limit— with $J_z=$ 1 and $g_z\mu_B=$ 1. 
Figure \ref{fig:5}(b) shows the $\frac{c_h}{t}=\frac{1}{t}\left(\frac{\partial e}{\partial t}\right)_h$ contour ($e \equiv E_\mathrm{mol}/J_z$) and isentropic lines, calculated over the parameter range equivalent to the experimental observations in Fig. \ref{fig:5}(a).
The calculated heat capacity successfully reproduced the dome-shaped PM-UUD phase boundary connected to the PM-UUU boundary at its high-field end. The isentropic lines also closely resemble the experimentally observed quasi-adiabatic MCE lines shown in Fig. \ref{fig:5}(a). The comparison ensures that the numerical calculations broadly reproduce the experimental phase diagram. 

To explore the nature of the new phase observed around 20 T and below 3 K, we selected a few values of $h$ and performed calculations with finer temperature intervals. The selected calculations paths are marked with vertical lines in Fig. \ref{fig:5}(b), and the corresponding $c_h(t)$ curves are shown in Fig. \ref{fig:5}(d). For comparison, Fig. \ref{fig:5}(c) shows the experimental $C_m(T)$ selected at the magnetic fields marked with vertical lines in Fig. \ref{fig:5}(a). At $h =$ 2.50, a single $\lambda$-shaped peak is observed indicating the PM-UUD transition. At $h=$ 3.30, a broad hump appears instead of a peak, signaling the PM-UUU transition. These results are consistent with the experimental observations at $\mu_0H=$ 18 T and 22 T, respectively. At $h=$ 2.84 and 2.86, which are close to the high-field boundary of the UUD phase, the $c_h(t)$ curves exhibited a two-peak structure consistently with the experimental data plotted in Fig. \ref{fig:5}(c). In Figs. \ref{fig:5}(e) – \ref{fig:5}(g), we display the net spin moments obtained from three different temperatures at $h=$ 2.86. At $t =$ 0.139, which is above the upper peak, spin moments align along the $c$ axis, reflecting finite magnetization in the PM phase under strong magnetic field [Fig. \ref{fig:5}(e)]. As the temperature is lowered to $t =$ 0.050, just below the upper peak, the spin components along the c axis remain almost unchanged. However, we notice that bond-nematic in-plane spin correlations develop across the nearest-neighbor bonds. We calculated the in-plane spin correlation $\langle S_i^xS_j^x+S_i^yS_j^y \rangle$ and found that it becomes significantly enhanced along one specific bond direction, despite the underlying three-fold lattice symmetry [Fig. \ref{fig:5}(f)]. This pronounced directional anisotropy breaks lattice rotational symmetry, allowing us to identify this regime as a bond-nematic phase \cite{Little2020,Nedic2023}. Note that $\langle S_i^xS_j^x+S_i^yS_j^y \rangle$ is finite but uniform for $t =$ 0.139 in the PM phase [Fig. \ref{fig:5}(e)]. 
This bond-nematic order is a $q = 0$, three-state Potts director order associated with broken $C_3$ lattice rotational symmetry: a single bond orientation is selected uniformly across the lattice, while $\langle S^{\pm}\rangle = 0$ and $\langle S^z\rangle$ acquires no additional modulation. Consequently, the order resides entirely in bond variables without any accompanying spin texture or magnetic Bragg peaks. It thus constitutes the composite order left behind when the superfluid coherence of the $\Psi$-SS melts, and its microscopic origin in the oriented domain-wall excitations of the three-sublattice order is outlined in the Discussion.
Finally, below the lower peak at $t =$ 0.032, two thirds of the spins
point up while one third point down, indicating the stabilization of the
UUD phase.
 
\section{Discussion}

By combining high-field experimental probes up to 25 T with tensor-network calculations, we demonstrate that the phase diagram of the $S$=1/2 XXZ triangular-lattice antiferromagnet is far richer than the canonical sequence of transitions (Y-SS $\rightarrow$ UUD $\rightarrow$ $\Psi$-SS). In the strong easy-axis regime relevant to K$_2$Co(SeO$_3$)$_2$, we discover intermediate phases in the low- and high-field boundaries of the UUD phase. 

At zero field, the coplanar Y-SS melts in two steps: the system first loses XY phase coherence at low temperatures and subsequently loses the $Z_6$ order that originates from quantum fluctuations lifting the macroscopic degeneracy of the UUD/DDU manifold via an order-by-disorder mechanism. When a magnetic field is applied, this discrete $Z_6$ symmetry is explicitly lifted: the Zeeman energy splits the sextet,
lowering the three UUD states while raising their time-reversed DDU partners. The $\lambda$-line then marks the sharp three-state Potts transition at which the $C_3$ sublattice choice locks, whereas the crossover below it marks the distinct, gradual freezing of the remaining polarity fluctuations - thermally excited minority (DDU) regions embedded in the UUD background, which incur little additional Ising-exchange energy within the nearly degenerate manifold but are increasingly suppressed by the Zeeman splitting. The former transition is set by the transverse $U(1)$ stiffness, which is suppressed by the longitudinal field as the transverse condensate competes with the field-aligned polarization, whereas the latter is governed by the polarity sector, which is protected by a Zeeman gap that grows with field. The low-field crossover is thus a $Z_6$ fluctuation regime - the finite-field remnant of the polarity ($Z_2$) half of the clock order, continuously connected at $B \rightarrow 0$ to the critical regime between the two BKT temperatures.

In the high-field regime between the UUD and UUU phases, our finite-temperature tensor network calculations reveal a transition sequence from the PM via bond-nematic to the UUD that accounts for the experimental specific heat data. The mechanism of this bond-nematicity is inherited from the parent $\Psi$-SS through its domain-wall excitations. As the $\Psi$-SS melts near the plateau boundary, the relevant low-energy objects are not isolated pointlike spin flips but extended, oriented domain walls of the three-sublattice ($Z_3$) order, whose transverse-exchange kinetic energy is locked to their orientation. A fluid of such walls, collectively aligned along one of the three equivalent lattice directions, yields a bond energy $\langle S_i^{x} S_j^{x} + S_i^{y} S_j^{y} \rangle$ that is systematically enhanced along one bond direction even after
$\langle S^{\pm} \rangle$ has averaged to zero, three-state Potts director order that partially breaks the discrete $C_3$ rotational symmetry inherent to the $\Psi$-SS phase. Crucially, the two sectors of the composite order are protected by parametrically different energy scales: the director sector is stabilized at first order in $J_{xy}$,
giving an ordering scale of a few kelvin, whereas the $U(1)$ phase coherence rides on a superfluid stiffness that collapses at the edges of the narrow $\Psi$-SS window, pushing its scale below $\sim 0.3$~K. A detailed theoretical analysis of the finite-temperature bond nematicity will be presented elsewhere \footnote{W. Cho \textit{et al.}, in preparation.}.

We note that a recent study reported a similar thermodynamic anomaly near the high-field boundary of the UUD phase and attributed it to a supersolid transition \cite{Chen2026}. However, given that the low-field Y-SS, derived from the same Hamiltonian, orders only below $T \approx 0.3$ K, a supersolid transition at 3 K or above lacks a natural energy scale. Moreover, such an interpretation would require the restoration of continuous $U(1)$ symmetry upon cooling into the UUD phase - an inverted sequence that is not supported by our simulations. In contrast, the bond-nematic scenario naturally accounts for the anomaly: its ordering scale is set by $O(J_{xy})$, and only a discrete symmetry is broken above the supersolid, thereby resolving both difficulties.

The discovery of intermediate crossover and bond-nematic regimes in K$_2$Co(SeO$_3$)$_2$ exemplifies a fundamental organizing principle in frustrated magnetism: the interplay of frustration, symmetry, quantum fluctuations, and entropy generates a hierarchy of intertwined orders. Both the low-field crossover and the high-field bond-nematic phase illustrate how spin-supersolid order evolves into intermediate regimes once its primary coherence is lost — a polarity-fluctuation crossover at low fields, and a composite bond order at high fields. These fluctuation-stabilized intermediates offer a fertile playground for uncovering hidden and unconventional orders. We note that our specific-heat measurements show good agreement with theoretical simulations. However, experimentally confirming the bond-nematic order is extremely challenging due to its intrinsically hidden nature. Further studies are therefore needed to validate this scenario.

\section{Summary} 

By integrating high-resolution thermodynamic measurements with ground-state and finite-temperature tensor-network calculations, we have mapped the rich phase landscape of the spin-supersolid system K$_2$Co(SeO$_3$)$_2$ going beyond the canonical supersolid paradigms. Our comprehensive study uncovers two distinct intermediate regimes flanking the UUD plateau: a low-field crossover rooted in the zero-field $Z_6$ BKT transition, and a putative high-field bond-nematic phase characterized by broken lattice rotational symmetry. Numerical calculations establish that the high-field ground state is a quantum-fluctuation-stabilized $\Psi$-type SS rather than the V-type. These results demonstrate that the interplay of frustration and entropy in K$_2$Co(SeO$_3$)$_2$ separates the breaking of discrete and continuous symmetries into distinct stages, providing a framework for exploring intermediate regimes and composite orders in frustrated quantum magnets.

\begin{acknowledgments}
We are grateful to Eun-Gook Moon and Leandro Chinellato for fruitful discussions. We acknowledge the financial support by the National Research Foundation (NRF) of Korea grant funded by the Ministry of Science and ICT (Grants No. RS-2023-00281839: S. J., J. H. K., S. B. L., K. Y. C., \& J. H. C.; RS-2020-NR049536: K. Y. C. \& J. H. C.; RS-2026-25489053: J. H. C.; RS-2023-00220471: H. Y. L.; RS-2024-00405264: J. K. \& S. J.; RS-2026-00281839 and FA23862514054: S.B.L). The work of M. A. was supported by the Japanese Society for the Promotion of Science KAKENHI (Grant No. JP25K00943) and Iketani Science and Technology Foundation. J. H. C. also acknowledges the Korea University internal grant. Part of this work was performed at HFLSM under the GIMRT Program of the Institute for Materials Research, Tohoku University (Proposal No. 202408-HMCGE-0519).
\end{acknowledgments}

\appendix


\nocite{*}

\bibliography{KCSO_reference}


\end{document}